\documentclass[trackchanges, twocolumn, twocolappendix]{aastex701}

\usepackage{amsmath}
\usepackage{graphicx}
\usepackage{mathtools}
\usepackage{hyperref}
\usepackage{tabularx}
\usepackage[dvipsnames]{xcolor}
\usepackage{booktabs} 
\usepackage{siunitx}
\usepackage{csquotes}
\usepackage{subfiles}
\usepackage{wasysym} 
\usepackage{enumitem}
\usepackage{makecell}
\usepackage{threeparttable}
\usepackage{multirow}

\newcommand{\bvec}[1]{\boldsymbol{#1}}

\graphicspath{}

\begin{document}

\title{An End-to-End Framework for Architecture Trades for the LIFE Space Mission}

\author[0009-0000-7417-3201]{Philipp A. Huber}
\affiliation{ETH Zurich, Institute for Particle Physics and Astrophysics, Wolfgang-Pauli-Strasse 27, 8093 Zurich, Switzerland}
\affiliation{National Center of Competence in Research PlanetS (\url{www.nccr-planets.ch})}
\email[show]{huberph@phys.ethz.ch}
\correspondingauthor{Philipp A. Huber}

\author[0000-0002-5476-2663]{Felix A. Dannert}
\affiliation{ETH Zurich, Institute for Particle Physics and Astrophysics, Wolfgang-Pauli-Strasse 27, 8093 Zurich, Switzerland}
\affiliation{National Center of Competence in Research PlanetS (\url{www.nccr-planets.ch})}
\email{fdannert@pyhs.ethz.ch}

\author[0000-0002-2215-9413]{Romain Laugier}
\affiliation{Institute of Astronomy, KU Leuven, Celestijnenlaan 200D, 3001, Leuven, Belgium}
\email{romain.laugier@kuleuven.be}

\author[0000-0003-3992-342X]{Jonah T. Hansen}
\affiliation{ETH Zurich, Institute for Particle Physics and Astrophysics, Wolfgang-Pauli-Strasse 27, 8093 Zurich, Switzerland}
\affiliation{National Center of Competence in Research PlanetS (\url{www.nccr-planets.ch})}
\email{johansen@pyhs.ethz.ch}

\author[0000-0001-9250-1547]{Adrian M. Glauser}
\affiliation{ETH Zurich, Institute for Particle Physics and Astrophysics, Wolfgang-Pauli-Strasse 27, 8093 Zurich, Switzerland}
\affiliation{National Center of Competence in Research PlanetS (\url{www.nccr-planets.ch})}
\email{glauser@phys.ethz.ch}

\author[0000-0003-3829-7412]{Sascha P. Quanz}
\affiliation{ETH Zurich, Institute for Particle Physics and Astrophysics, Wolfgang-Pauli-Strasse 27, 8093 Zurich, Switzerland}
\affiliation{National Center of Competence in Research PlanetS (\url{www.nccr-planets.ch})}
\affiliation{ETH Zurich, Department of Earth Sciences, Sonneggstrasse 5, 8092 Zurich, Switzerland}
\email{sascha.quanz@pyhs.ethz.ch}

\collaboration{all}{(LIFE Collaboration)}

%
%

\begin{abstract}
Determining the prevalence of life in the Solar neighborhood requires the atmospheric characterization of a few dozen nearby temperate terrestrial exoplanets. This requirement drives the architecture selection for the LIFE space mission, which features a formation-flying nulling interferometer observing in the mid-infrared. To facilitate this selection process, we develop an end-to-end framework to estimate the exoplanet detection yield of an arbitrary instrument architecture while explicitly considering correlated instrumental errors and their treatment. We apply it to compare the performance of three architectures previously considered for LIFE: a dual Bracewell nuller in an X-configuration (DBW-X), a four-input kernel nuller in a kite configuration (K4-Kite), and a five-input kernel nuller in a pentagon configuration (K5-Pentagon). We find that within two years, the DBW-X detects $\approx 66$ ($50$), the K4-Kite $\approx 73$ ($54$), and the K5-Pentagon $\approx 57$ ($37$) temperate terrestrial exoplanets under low (high) instrumental perturbations.
These findings depend on several study-specific factors, such as the adopted stellar catalog or planet population, which can change their relative performance. The sensitivity of these results highlights the need to carefully consider such factors in ongoing systematic architecture trade studies for LIFE, for which our end-to-end framework provides a robust foundation.
\end{abstract}


%
%

%
%

\section{Introduction}\label{sec:intro}
The question of the existence of life beyond the Solar System dates back many centuries but has transformed from a purely philosophical to a scientific one only in the last few decades \citep[][]{Tarter2001}. Today, we are at a unique point in our history where technology is reaching a level of maturity that could allow us for the first time to directly detect signs of life on a distant world. It is therefore a major goal of the contemporary astrophysics community to search for temperate terrestrial exoplanets similar to Earth and investigate their atmospheres for their habitability and potential biosignatures \citep[][]{Snellen2019, https://doi.org/10.48550/arxiv.1912.06219, https://doi.org/10.48550/arxiv.2001.06683,  Quanz2021}. If we were to succeed with this endeavor, it could fundamentally transform our understanding of our place in the Universe. Therefore, it is even more important that a biosignature-hunting mission is set up in a way such that the absence of any biosignature detections, i.e. a null result, is still a scientifically valuable result. This requires a certain statistical robustness, which corresponds to a minimum number of planets that should be observed, as outlined by \cite{Quanz2021}. They argue that a total of 30 or 50 temperate terrestrial planets are required to reject a fraction of habitable planets $\eta_\text{hab} \gtrsim \SI{50}{\%}$ or $\eta_\text{hab} \gtrsim \SI{30}{\%}$, respectively, with a $5\sigma$ significance. Note that here $\eta_\text{hab}$ is \enquote{the fraction of terrestrial exoplanets that reside in the empirical habitable zone (HZ) around their host star and provide conditions for liquid water to exist.} An alternative analysis is provided by \cite{Angerhausen2025}, who use a Bayesian framework to show that, under the idealized assumption of \enquote{perfect} observations, a sample of 20--50 planets can provide statistically meaningful constraints on the prevalence of life or habitability.\par

These are the kinds of considerations that drive the requirements for the upcoming LIFE space mission, a mission featuring a formation-flying mid-infrared (MIR) nulling interferometer \citep[][]{Quanz2022}. The current reference design for LIFE is based on a so-called dual Bracewell nuller with four collectors in an X-array configuration \citep[][]{Glauser2026}; however, its final implementation is still subject to ongoing research. In fact, this reference design has mainly been adopted as a result of NASA's TPF-I \citep[][]{lawson_terrestrial_2007} and ESA's Darwin \citep[][]{Cockell2009} mission concept studies conducted in the early 2000s. Within the context of these studies, many different architectures have been explored. The majority of them were based on a dual Bracewell beam combiner \citep[][]{Angel1997}, but featured a variety of array geometries, such as the aforementioned X-array \citep[][]{Dubovitsky2004}, the diamond array or the Z-array (Anders Karlsson, ESA). Also, two three-collector designs based on a three-way nulling scheme with an equilateral triangle and a linear array geometry were considered \citep[][]{Karlsson2004}.\par

Since then, however, our understanding of beam combiners has advanced significantly and new technologies have become available. \cite{Guyon2013} proposed an algorithm to design optimal beam combiners for a given array geometry and outlined the relationship between that array geometry and the maximum achievable \enquote{null}. This development was followed by the introduction of kernel nulling by \cite{Martinache2018}. In their work, the authors present a procedure to derive mathematical representations of beam combiners from whose outputs so-called kernels can be built. These kernels are sometimes also referred to as differential outputs and exhibit an inherent robustness against certain instrumental errors.\par

Exploring these new developments is part of the ongoing definition of the final architecture of LIFE. To compare different technologies in a meaningful manner, models and tools are required that can suitably capture their characteristics. In that regard, exoplanet detection (and characterization) yield studies that estimate the scientific yield on a mission level serve as a state-of-the-art method, as they allow for a straightforward validation of a given instrument design against the science requirements mentioned above \citep[e.g.][]{Kammerer2017, Quanz2022, Kammerer2022}. However, due to the complexity and computational resources required for these kinds of calculations, previous yield estimates have relied on simple instrument models and assumptions, while more complex issues, such as explicit modeling and processing of instrumental perturbations and correlated noise, have been treated in isolated studies \citep[][]{Huber2025, Dannert2025}. In fact, "integrated modeling" remains a challenge since the days of the TPF-I studies \citep[][]{lawson_terrestrial_2007}, but has now regained relevance in the context of LIFE.\par

While the previous yield studies for LIFE that included proper mission scheduling all assumed the reference design, first efforts to compare this reference design with kernel nulling-based architectures on a mission level were made by \cite{Hansen2022}. The authors propose three kernel nullers based on three, four, and five collectors and calculate the detectable number of planets per architecture akin to a yield estimate. It must be noted, however, that no mission scheduling is applied and constant integration times per target assumed instead, which makes a comparison to other yield estimates not straightforward. Also, instrumental noise is only implicitly included in that analysis. It was, however, addressed in a follow-up study by \cite{Hansen2023}, in which the authors compared low-level performance metrics such as the null depth and null stability, while considering certain instrumental perturbations.\par

This work was followed by \cite{https://doi.org/10.3929/ethz-c-000788668} and marks the first time instrumental perturbations are explicitly considered in the context of yield estimates for LIFE. The author uses a semi-analytical approach \citep[][]{Lay2004, Dannert2025} to model perturbed instruments and uses an adapted version of \textsc{LIFEsim} \citep[][]{Dannert2022} -- a mission simulator for LIFE -- to derive both detection and characterization yield estimates for the LIFE reference design. In the context of this work, however, there are two main limitations to this semi-analytical approach: First, the underlying mathematical formalism is based on a second-order approximation of the signal and noise in frequency-space, which complicates the modeling of arbitrary architectures. Second, signal and noise across different wavelength bins are assumed to be uncorrelated, which we know not to be the case \citep[][]{Lay2006, Laugier2023, Huber2025}.\par

A study by Rutten et al. 2026 (submitted) continued these efforts by comparing formation-flying and connected arrays based on dual Bracewell nulling. They use the instrument simulator \textsc{PHRINGE} \citep[][]{https://doi.org/10.5281/zenodo.16615127}, which implements a fully numerical approach to calculate signal and noise contributions from perturbed instruments and thus also includes spectrally correlated noise. The impact of these correlations is reduced through post-processing techniques \citep[][]{Ceau2019, Laugier2023, Huber2025}, which will also be done in this work. Instead of calculating yield estimates, however, the authors use the observable volume of the HZ as a performance metric, which allows for a relative performance comparison, but makes a direct validation against the science requirements not straightforward. \par

In this work, we provide the first integrated framework for performance evaluations on a mission-level by linking the instrument model implemented in \textsc{PHRINGE} with the mission scheduler implemented in \textsc{LIFEsim}. This enables the calculation of detection yield estimates for arbitrary architectures allowing for a direct validation against the top-level LIFE science requirements. We demonstrate the framework on an exemplary comparison of the reference design and two kernel nuller-based architectures previously considered in \cite{Hansen2022}. The different architectures are described in more detail in Section \ref{subsec:comparing_architectures}. Sections \ref{subsec:instrument_performance_model} and \ref{subsec:mission_level_metrics} outline the methodology for calculating the yields. We present the results of our analysis in Section \ref{sec:results} and discuss them in Section \ref{sec:discussion}. Finally, we conclude our work in Section \ref{sec:conclusion}.

%
%

\section{Methods}\label{sec:methods}

\subsection{Comparing Instrument Architectures}\label{subsec:comparing_architectures}
The architectures considered here are the LIFE reference design \citep[][]{Glauser2026}, i.e. a dual Bracewell nuller in an X-configuration (DBW-X), a four-input kernel nuller in a kite configuration \citep[K4-Kite,][]{Hansen2022}, and a five-input kernel nuller in a pentagon configuration \citep[K5-Pentagon,][]{Hansen2022}. All three arrays are assumed to rotate around their centers to modulate the planet signal. An illustration of the three configurations is given in Figure \ref{fig:architecture_overview} (top) and the corresponding mathematical representation of the architectures in Appendix \ref{sec:app_math_rep_arch}.
\begin{figure}
    \centering
    \includegraphics[width=\linewidth]{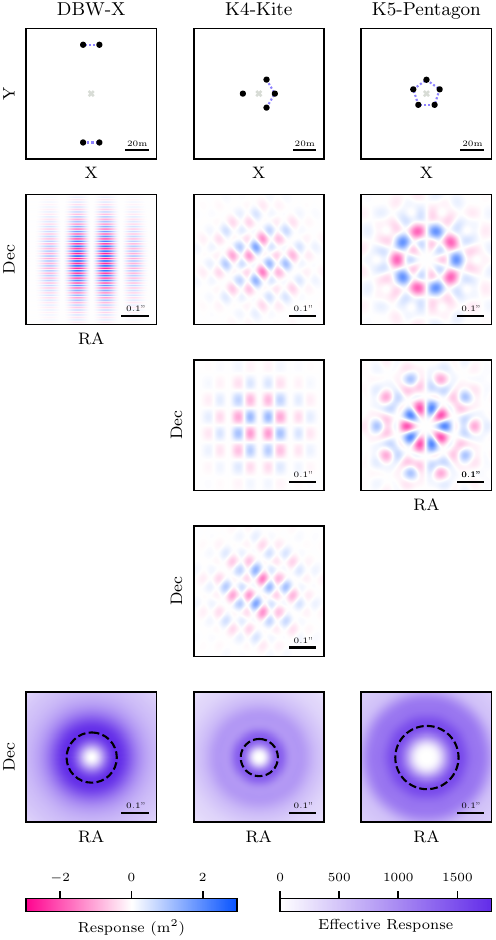}
    \caption{Overview of the architectures compared in this work. \textit{Top Panels:} Physical positions of the collector spacecraft (black dots). The DBW nuller is shown in a 1:6 baseline ratio X-configuration, the K4 nuller in a symmetrical kite configuration, and the K5 nuller in a regular pentagon configuration. The gray cross corresponds to the center of rotation of the array, and the violet dotted lines to the nulling baselines (here, $b_\text{n}=\SI{15}{m}$ for all). \textit{Center Panels:} Illustration of the kernel maps (instrument response) at $\lambda\approx\SI{8.3}{\mu m}$ projected onto the sky. The DBW nuller has one kernel output, the K4 nuller has three, and the K5 nuller has two. \textit{Bottom Panels:} Effective response maps assuming a blackbody reference spectrum with $T=\SI{254}{K}$ projected onto the sky. The black dashed circle indicates the separation of maximum effective response.}
    \label{fig:architecture_overview}
\end{figure}\par

The DBW-X can, in fact, also be considered a kernel nuller with a single kernel, whereas the K4-Kite produces three and the K5-Pentagon two (see Figure \ref{fig:architecture_overview}, center panels). A proper comparison must account for these architectural differences. This is especially relevant when determining the optimum nulling baseline length (violet dotted lines in top panels of Figure \ref{fig:architecture_overview}), $b_\text{n}$, for the observation of a specific target. Indeed, the sensitivity of the instrument to an object located at a specific angular separation depends strongly on $b_\text{n}$. In previous studies, the nulling baseline was usually optimized to maximize the sensitivity in a specific kernel, $k$, and at a specific reference wavelength, $\lambda_\text{ref}$, through the use of the so-called modulation efficiency, $\xi_{k, \ell}$ \citep[][]{Dannert2022}. The modulation efficiency is defined as the temporal root mean square (rms) of the instrument response:
\begin{equation}\label{eq:mod_eff}
    \xi_{k, \ell}(\bvec{\alpha})=\sqrt{\Big\langle R^2_{k, \ell, t}(\bvec{\alpha})\Big\rangle_t}.
\end{equation}
Here, $\bvec{\alpha}$ corresponds to the sky coordinates, $R_{k, \ell, t}$ is the instrument response (see again Figure \ref{fig:architecture_overview}, center panels), for kernel, $k$, wavelength bin, $\ell$, and time step, $t$, and the angular brackets denote the rms. Since the interferometric fringes scale with the baseline lengths, the angular separation, $\alpha_{\xi, \text{max}, k, \ell}=\arg\max_{{\alpha}} \xi_{k, \ell}({\alpha})$, at which the modulation efficiency is maximum, is also a function of the (nulling) baseline length. The two quantities are related through
\begin{equation}\label{eq:nulling_baseline}
    b_{\text{n}, k, \ell}=c_{k}\cdot \lambda_\text{ref} / \alpha_{\xi, \text{max}, k, \ell},
\end{equation}
where $c_k$ is an architecture-dependent constant. Typically, a reference wavelength between $\SI{10}{\mu m}$ and $\SI{15}{\mu m}$ has been assumed in Equation (\ref{eq:nulling_baseline}), as one expects a strong signal from a planetary companion at these wavelengths.\par

In this work, our objective is to compare the global detection performance of the different architectures. Rather than optimizing the nulling baseline for maximum signal in an individual kernel and wavelength, we thus want to maximize the kernel- and wavelength-integrated signal. Akin to the expression for the modulation efficiency in Equation (\ref{eq:mod_eff}), we define the generalized \enquote{effective response},
\begin{equation}\label{eq:effective_response}
    \Xi(\bvec{\alpha})\coloneqq \sqrt{\sum_{k, \ell, t}\left( \Delta \tau_t \Delta\lambda_\ell F_{\text{p}, \ell} R_{k, \ell, t}(\bvec{\alpha})\right)^2},
\end{equation}
where $\Delta \tau_t$ is the detector integration time at time step $t$, $\Delta \lambda_\ell$ is the wavelength bin width of bin $\ell$, and $F_{\text{p}, \ell}$ is a reference planet spectrum that allows additional weighting across the wavelength bins. Figure \ref{fig:architecture_overview} (bottom) shows the effective response for the three architectures using a blackbody reference spectrum with $T=\SI{254}{K}$. A statistical rationale for the definition of $\Xi$ is given in Appendix \ref{sec:app_eff_response}.\par

\begin{figure}
    \centering
    \includegraphics[width=\linewidth]{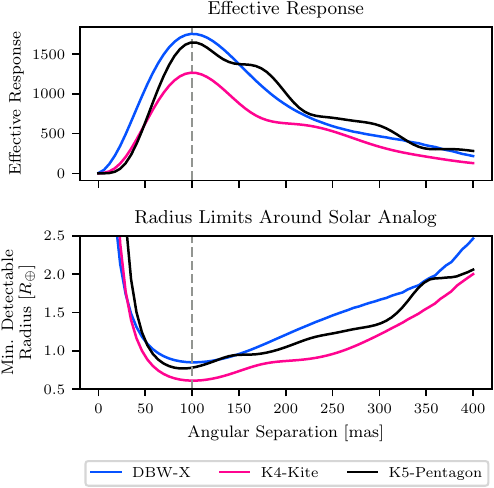}
    \caption{\textit{Top:} Effective response with baselines optimized for an angular separation of $\SI{100}{mas}$ and a reference blackbody spectrum with $T=\SI{254}{K}$. \textit{Bottom:} Radius limits for a four-hour observation of a solar analog at $\SI{10}{pc}$, assuming an exozodi level of $\SI{3}{z}$ and a planet blackbody spectrum with $T=\SI{254}{K}$. Perturbation levels of $\delta A_\mathrm{rms}=\SI{1}{\permil}$, $\delta p_\mathrm{rms}=\SI{1}{nm}$, and $\delta \theta_\mathrm{rms} = \SI{1}{mrad}$ have been assumed.}
    \label{fig:sensitivity_limits_comparison}
\end{figure}

Based on Equation (\ref{eq:effective_response}), we can now write a similar relation to Equation (\ref{eq:nulling_baseline}) to determine the globally optimized nulling baseline for a given architecture:
\begin{equation}\label{eq:baseline}
    b_{\text{n}, 0}=C_0/\alpha_{\Xi, \text{max}},
\end{equation}
where $C_0$ is again an architecture-dependent constant that we can derive numerically, and $\alpha_{\Xi, \text{max}}=\arg\max_{{\alpha}}\Xi({\alpha})$. The separation at maximum effective response is indicated by the black dashed circle in Figure \ref{fig:architecture_overview}. In fact, Equation (\ref{eq:baseline}) with $C_0=\text{const.}$ only holds if we assume an infinite field of view (FOV) in the calculation of $\Xi$. However, the finite acceptance angle of a single-mode fiber---used for spatially filtering residual wavefront errors in the current reference design \citep[][]{Glauser2026}---limits the FOV and we therefore assume the Gaussian FOV taper function derived by \cite{https://doi.org/10.48550/arxiv.2602.02279} (see again center panels of Figure \ref{fig:architecture_overview}). As a result, the position of the maximum of the effective response is shifted for short nulling baselines with the shift approaching zero for increasing baselines. To account for this, we add a correction term, $\gamma$, to $C_0$ and define
\begin{equation}\label{eq:c_correction}
    C(b_{\text{n}, 0})\coloneqq C_0+\gamma(b_{\text{n}, 0}).
\end{equation}
We model the correction term as $\gamma(b_{\text{n}, 0})=-c_0\exp(-b_{\text{n}, 0}/c_1)$, where $c_0$ and $c_1$ are constants that we fit numerically. Table \ref{tab:constants} lists the approximate values of $C_0$ and the correction term $\gamma$ at $b_{\text{n}, 0}=\SI{10}{m}$.
\begin{table}
\centering
    \caption{Approximate values for the nulling baseline scaling constants and correction terms, assuming a blackbody reference spectrum $F_{\text{p}, \ell}$ with $T=\SI{254}{K}$.}
    \label{tab:constants}
    \begin{tabular*}{\columnwidth}{@{\extracolsep{\fill}} l c c @{}}
    \toprule
        Architecture &  $C_0 [\SI{}{rad.m]}$ & $\gamma(b_{\text{n}, 0}=\SI{10}{m}) [\SI{}{rad.m]}$\\\midrule
        DBW-X &  $7.85\times 10^{-6}$& $-1.49\times 10^{-6}$\\
        K4-Kite &  $5.36\times 10^{-6}$& $-0.37\times 10^{-6}$\\
        K5-Pentagon &  $9.68\times 10^{-6}$& $-1.21\times 10^{-6}$\\
        \bottomrule
    \end{tabular*}
\end{table}
The corrected nulling baseline length, $b_\text{n}$, can then be calculated equivalently to Equation (\ref{eq:baseline}) by using $C(b_{\text{n}, 0})$. The result is illustrated in the top panel of Figure \ref{fig:sensitivity_limits_comparison}. It shows the cross section of the effective response (cf. bottom panels of Figure \ref{fig:architecture_overview}) optimized for an angular separation of \SI{100}{mas}. 
Note that, contrary to Figure \ref{fig:architecture_overview}, this leads to different nulling baseline lengths for the different architectures.\par

Finally, we want to emphasize here that baseline optimization is a complex topic. The modulation efficiency used in previous work and the effective response used in this work are both measures of the signal collected during an observation. In particular, in their current forms, they do not consider any noise terms and may thus maximize signal, but not necessarily signal-to-noise. \cite{https://doi.org/10.48550/arxiv.2605.06648} investigate this issue more closely and show that quantities like the stellar luminosity and the target distance also impact the optimum baseline length significantly. However, including this in our analysis is beyond the scope of this work and therefore the baseline optimization done here should be considered a conservative approximation of the truly optimum case. 

\subsection{Instrument Performance Model}\label{subsec:instrument_performance_model}

As an instrument simulator, we use the Monte Carlo-based synthetic data generation tool for nulling interferometers, \textsc{PHRINGE} \citep[][]{https://doi.org/10.5281/zenodo.16615127}. \textsc{PHRINGE} was specifically designed to allow for high flexibility in the modeling of instrument architectures paired with the ability to simulate instrumental perturbations. It is able to model dynamic perturbations in the beam amplitudes, pistons, and polarization rotation angles, which we refer to by $\delta A$, $\delta p$, and $\delta \theta$, respectively. In this work, we use a base level of perturbations specified by $\delta A_\mathrm{rms}=\SI{1}{\permil}$, $\delta p_\mathrm{rms}=\SI{1}{nm}$, and $\delta \theta_\mathrm{rms} = \SI{1}{mrad}$, assuming a pink noise power spectrum \citep[][]{Huber2025}, similar to that used by \cite{Lay2004}. We keep the relative scaling between the three perturbation terms fixed and vary them by a common scaling factor, $P\in [0, 10]$, as individually varying them in the yield calculations would be computationally prohibitive and is beyond the scope of this study. In Appendix \ref{sec:app_sensitivity_perturbation_ratio}, we examine this approach in more detail by comparing the sensitivity of the three architectures to the individual perturbation terms using radius limits, and show that their relative responses are broadly comparable across the parameter space considered here. The instrument parameters used for the calculations in this work are given in Table \ref{tab:mission_parameters}.
\begin{table}
    \begin{threeparttable}[b]
    \caption{Instrument parameters used for the calculations done in this work.}
    \label{tab:mission_parameters}
    \begin{tabularx}{\linewidth}{lll}\toprule
        Symbol & Value & Description \\\midrule
        $\Delta t$ & $t_\text{int}/200$\tnote{a} & Detector integration time\\
        $P_\text{rot}$ & $t_\text{int}$\tnote{a} & Array rotation period\\
        $D$ & $\SI{3.5}{m}$\tnote{b,c} & Aperture diameter\\
        $R$ & 20\tnote{d} & Spectral resolving power\\
        $\lambda_\text{min}$ & $\SI{4}{\micro m}$\tnote{c} & Minimum wavelength\\
        $\lambda_\text{max}$ & $\SI{18.5}{\micro m}$\tnote{c} & Maximum wavelength\\
        $\eta_\text{tot}$ & $\SI{15}{\%}$\tnote{c} & Total instrument throughput\\
        $\eta_\text{qe}$ &  $\SI{60}{\%}$\tnote{c} & Detector quantum efficiency\\
        $t_\text{slew}$ & $\SI{10}{h}$ & Slew time between targets\\
        $\delta A_\text{rms}$ & $\SI{1}{\permil}$\tnote{e} & Base amplitude perturbation rms\\
        $\delta p_\text{rms}$ & $\SI{1}{nm}$\tnote{e} & Base piston perturbation rms\\
        $\delta \theta_\text{rms}$ & $\SI{1}{mrad}$\tnote{e} & Base polarization perturbation rms\\
        \bottomrule
    \end{tabularx}
    \begin{tablenotes}
        \item [a] The total integration time $t_\text{int}$ per target is typically determined by the mission scheduler.
        \item [b] For the DBW-X and K4-Kite. For the K5-Pentagon, $D=\SI{3.13}{m}$ to conserve total collecting area.
        \item [c] According to the LIFE reference design described in \cite{Glauser2026}.
        \item [d] We use $R=20$ instead of $R=100$ to conserve computational resources. Since, in this work, we are concerned with band-integrated detection performance rather than characterization, this choice should not impact the results significantly.
        \item [e] The base perturbation levels are scaled throughout this work by the perturbation scale factor, $P\in [0, 10]$.
    \end{tablenotes}
    \end{threeparttable}
\end{table}\par

As described by, e.g., \cite{Lay2006, Laugier2023, Huber2025}, instrumental perturbations can lead to correlated errors in the data that must be accounted for to ensure proper interpretation thereof. We assume that our data can be described as
\begin{equation}\label{eq:data_model}
    \bvec{y}'=\bvec{x}'+\bvec{n}',
\end{equation}
where $\bvec{x}'$ is the true signal of interest, i.e., a planet signal, and $\bvec{n}'\sim \mathcal{N}(0, \bvec{\Sigma})$ is the noise with covariance $\bvec{\Sigma}$. 
\begin{figure*}
    \centering
    \includegraphics[width=\linewidth]{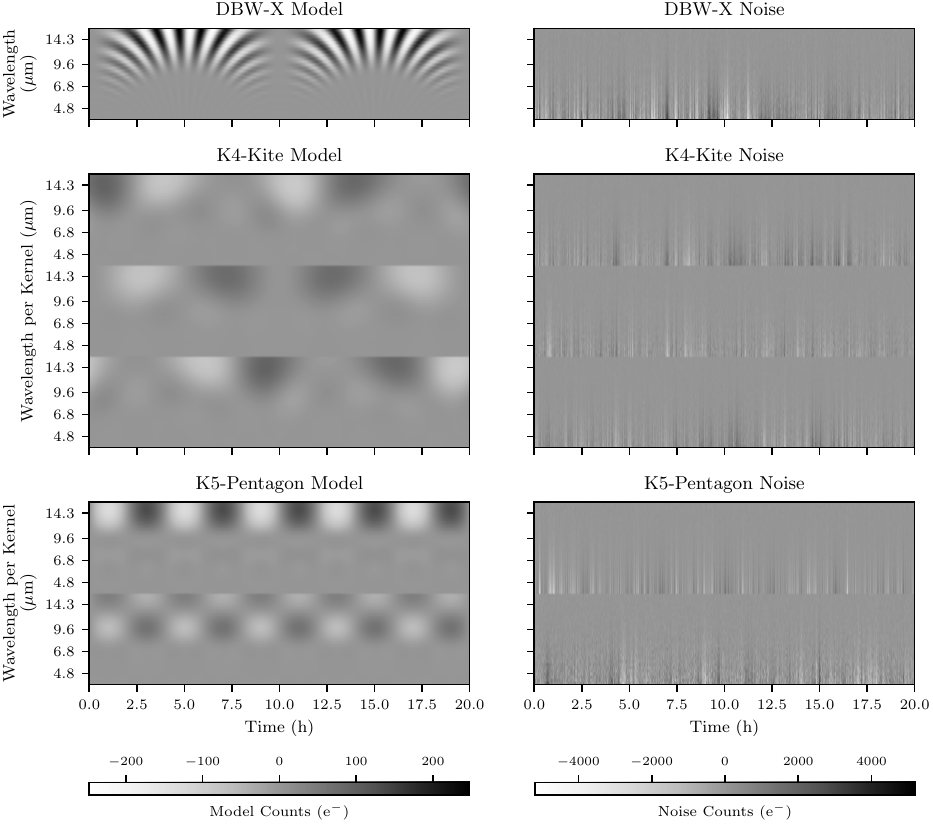}
    \caption{Unwhitened model and noise counts per kernel in photoelectrons for an Earth twin with a blackbody spectrum with $T=\SI{254}{K}$ around a solar analog at $\SI{10}{pc}$. An integration time of $\SI{20}{h}$ and perturbation levels of $\delta A=\SI{1}{\permil}$, $\delta p=\SI{1}{nm}$, and $\delta \theta = \SI{1}{mrad}$ are assumed. Note that the wavelength bins are not linearly spaced across the vertical axes.}
    \label{fig:model_noise}
\end{figure*}
Figure \ref{fig:model_noise} illustrates the detector counts corresponding to model and noise for the different architectures for an example observation of an Earth twin around a solar analog. Notice that the noise contributions are not only significantly larger in magnitude, but, indeed, show strong correlations across the wavelength dimension in all kernels. To reduce the impact of these correlations on the measurement, we follow the same approach as \cite{Ceau2019, Laugier2023, Huber2025} and make use of so-called ZCA whitening.\par
\begin{figure*}
    \centering
    \includegraphics[width=\linewidth]{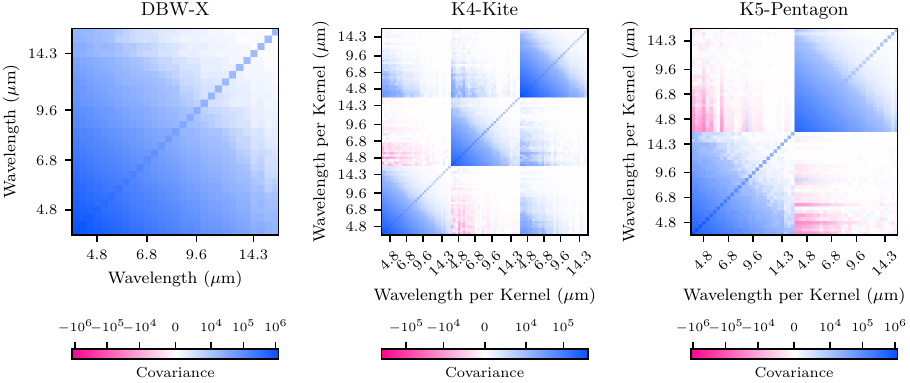}
    \caption{Covariance along kernels and wavelength bins for the three architectures. For an architecture featuring more than one kernel, the covariance is a block matrix with the covariance between the kernels in the off-diagonal blocks. The color scale follows a symmetric logarithmic scaling, with linear scaling between $\pm 10^4$.}
    \label{fig:cov}
\end{figure*}

Assuming we have an estimate of $\bvec{\Sigma}$, we can build a whitening matrix $\bvec{W}=\bvec{\Sigma}^{-1/2}$, which, when applied to Equation (\ref{eq:data_model}), yields a new data model,
\begin{equation}\label{eq:whitening}
\begin{aligned}
    \bvec{y}\coloneqq&\bvec{W}\bvec{y}'\\
    =&\bvec{W}\bvec{x}'+\bvec{W}\bvec{n}'\\
    \coloneqq&\bvec{x}+\bvec{n},
\end{aligned}
\end{equation}
where now $\bvec{n}\sim \mathcal{N}(0, \bvec{I})$. Here, we assume the true covariance is known up to photon noise by separately redrawing an instance of the noise and calculating the sample covariance from this. This approach is further discussed in Section \ref{subsec:dis:limitations}. An illustration of the covariance of the noise is given in Figure \ref{fig:cov}, indicating that there are not only correlations in wavelength but also between kernels.
The whitened data described in Equation (\ref{eq:whitening}) are used for hypothesis testing and to obtain a signal estimate, $\hat{\bvec{x}}$, from which the spectrum and bulk properties such as radius and temperature of the target planet are inferred.\par

The pipeline described above allows us to semi-analytically calculate the radius (sensitivity) limits of a given architecture, which will serve as the basis for the yield estimates described in Section \ref{subsec:mission_level_metrics}. To this end, we employ the Neyman-Pearson hypothesis test as done by \cite{Huber2025}, a likelihood-ratio test that can be regarded as the lower limit for detection performance, since it assumes full knowledge of the true signal, $\bvec{x}$, rather than relying on an estimate, $\hat{\bvec{x}}$. In that regard, the yield numbers in this work can therefore be considered best-case estimates. A more detailed mathematical description of the test is provided in Appendix \ref{sec:app_hypothesis_testing} for completeness. Here, we simply use the relation between the signal magnitude, $\eta \propto ||\bvec{x}||^2$, the probability of false alarm, $P_\text{fa}$, and the probability of detection, $P_\text{det}$:
\begin{equation}\label{eq:roc}
P_\text{det}(P_\text{fa})=1-\Phi\left(\Phi^{-1}(1-P_\text{fa})-\sqrt{\eta}\right),
\end{equation}
where $\Phi$ and $\Phi^{-1}$ are the cumulative distribution function (CDF) and inverse CDF of the standard Normal distribution, respectively. To determine the sensitivity limit around a given target, we consider a reference signal, $\bvec{x}_\text{ref}$, from a source with a certain reference spectrum, e.g. a blackbody spectrum with $T=\SI{254}{K}$ and a reference radius, $r_\text{ref}$. We then assume that this signal scales with the square of the radius, i.e. $\bvec{x}(r)=(r/r_\text{ref})^2\bvec{x}_\text{ref}$. Using $\eta= \left(r/r_\text{ref}\right)^4||\bvec{x}_\text{ref}||^2$, we can solve Equation (\ref{eq:roc}) for the minimum (limiting) radius, $r_\text{lim}$, that can be detected for a given $P_\text{fa}$, while assuming a certain $P_\text{det}$ for the test. In our work, we will use $P_\text{fa}= 2.87\times 10^{-7}$, corresponding to a $5\sigma$ detection, and $P_\text{det}=0.9$. We can write the solution to Equation (\ref{eq:roc}) directly as
\begin{equation}\label{eq:sensitivity_limit_radius}
    r_\text{lim}=r_\text{ref}\sqrt{\frac{\Phi^{-1}(1-P_\text{fa})-\Phi^{-1}(1-P_\text{det})}{||\bvec{x}_\text{ref}||}}.
\end{equation}
Figure \ref{fig:sensitivity_limits_comparison} (bottom) shows the radius limits based on Equation (\ref{eq:sensitivity_limit_radius}) for the three architectures considered here for a solar analog at $\SI{10}{pc}$. Note that the relative differences between the magnitudes of the curves in the top and bottom panels are a manifestation of the fact that the effective response considers signal only, while the radius limits are dependent on signal and noise. We will discuss this again in Section \ref{subsec:dis:k5}.

\subsection{Detection Yield Estimates}\label{subsec:mission_level_metrics}

\subsubsection{Stellar Sample and Planet Population}\label{subsubsec:stellar_sample}
As a basis for the yield estimates we use a subset of the Habitable Worlds Observatory Preliminary Input Catalog \citep[HPIC,][]{https://doi.org/10.48550/arxiv.2402.08038}. We limit our analysis to Sun-like stars within $\SI{30}{pc}$, considering only late K to early F main-sequence stars with $\SI{4370}{K}\leq T_\star \leq \SI{7310}{K}$. This results in a sample of 1051 stars. In 100 random draws, we populate these stars with planets based on the occurrence rates according to \textsc{hab2min} from \cite{Kammerer2022, Bryson2020} using \textsc{P-pop} \citep[][]{Kammerer2017}. 
\par
Regarding the number of detectable planets, we are most interested in temperate terrestrial planets in the empirical HZ \citep[][]{Kasting1993, Kaltenegger2017}. We consider a planet to be temperate, terrestrial and in the HZ if it has a radius of $\SI{0.5}{R_\oplus}\leq R_\text{p} \leq\SI{1.5}{R_\oplus}$ and its semi-major axis lies within the inner and outer edges of the HZ.

\subsubsection{Detection Time Calculation}\label{subsubsec:yields}
As mentioned in Section \ref{sec:intro}, most previous yield studies in the context of LIFE have assumed the reference design, i.e., the DBW-X architecture, and used (adapted versions of) \textsc{LIFEsim} for both the instrument model and the mission scheduling. The calculations performed within the \textsc{LIFEsim} framework are mostly based on photon-statistics and allow for a simple calculation of the integrated signal-to-noise ratio ($S/N$) of an observation by evaluating separately the signal and noise contributions. Using the scaling law,
\begin{equation}\label{eq:sn}
    (S/N)(t)=\sqrt{\frac{t}{t_0}}\left(S/N\right)_0,
\end{equation}
the time $t$, necessary to reach a certain $S/N$ (typically $S/N=7$ is required), which is used as a detection threshold, can be calculated from a reference observation reaching $(S/N)_0$ in time $t_0$. The relation in Equation (\ref{eq:sn}) is crucial in \textsc{LIFEsim}, as it provides an efficient way to calculate the actual integration time required for a detection based on one test calculation per planet in the catalog. The mission scheduler then uses these integration times to assign the observing time per stellar target in an optimal way. Note that \textsc{LIFEsim} typically assumes $P_\text{det}=0.5$ contrary to $P_\text{det}=0.9$ assumed in this work.\par
As described in \cite{Huber2025}, with the shift towards more elaborate Monte Carlo-based instrument simulators, such as \textsc{PHRINGE}, we have also moved away from pure photon statistics-based detection metrics towards more advanced statistical hypothesis tests (see also Section \ref{subsec:instrument_performance_model}). Thus, in the yield estimates performed in this work, the detection criterion is based on the Neyman-Pearson test, as anticipated in Section \ref{subsec:instrument_performance_model}. However, Equation (\ref{eq:sn}) is still valid in our case, as we are using whitened data and we can rewrite it in terms of our radius limit as
\begin{equation}\label{eq:radius_limit_scaling}
r_\text{lim}(t)=(t_0/t)^{1/4} r_{\text{lim}, 0}.
\end{equation}
For each target star in the catalog, we thus calculate the radius limits after one hour of integration, $r_{\text{lim}, 0}$, and then solve Equation (\ref{eq:radius_limit_scaling}) for $t$, setting $r_\text{lim}=R_\text{p}$. We then also use \textsc{LIFEsim} to distribute the mission time among the targets. Note that the current framework does not model an evolution of the state of the instrument throughout time or multiple observing epochs. For instance, the change in the Solar incident angle due to the rotation of the array could lead to a variation in the thermal state of the instrument on the order of the rotation period and break the assumption of a stationary instrument state \citep[e.g.][]{https://doi.org/10.3929/ethz-c-000788668}. The treatment of such effects is left to future work.

%
%

\section{Results}\label{sec:results}
We apply the framework described in Section \ref{sec:methods} to calculate detection yield estimates for the DBW-X, K4-Kite, and K5-Pentagon architectures. 

\subsection{Sensitivity to Mission Time \& Instrument Perturbations}\label{subsec:yields_sensitivity}
\begin{figure*}
    \centering
    \includegraphics[width=\linewidth]{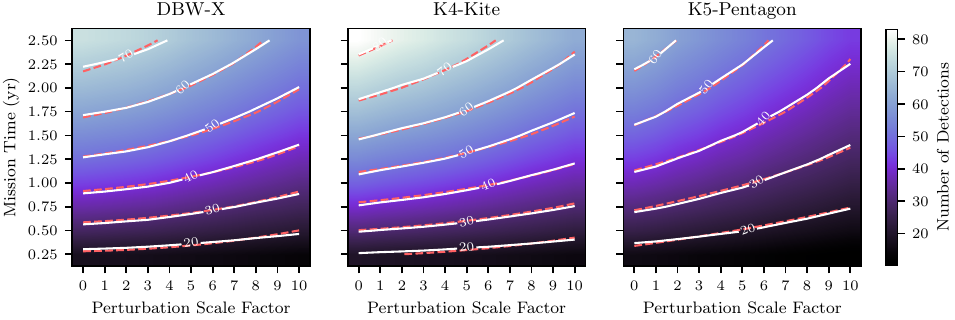}
    \caption{The number of detected temperate terrestrial planets in the HZ per architecture versus mission time and instrumental perturbation levels. The perturbation levels range from $(\delta A_\mathrm{rms}, \delta p_\mathrm{rms}, \delta \theta_\mathrm{rms}) =(\SI{0}{\permil}, \SI{0}{nm}, \SI{0}{mrad})$, i.e., $P=0$, to $(\SI{10}{\permil}, \SI{10}{nm}, \SI{10}{mrad})$, i.e., $P=10$. The light red dashed lines correspond to the second-order polynomial fits described in Equation (\ref{eq:poly_fit}). The results have been interpolated for this illustration.}
    \label{fig:yield_overview}
\end{figure*}

We first investigate how the number of detected temperate terrestrial HZ planets changes when increasing the total mission time from $t_\text{m}=\SI{0.25}{yr}$ to $t_\text{m}=\SI{2.5}{yr}$ and instrumental perturbation levels from $(\delta A_\mathrm{rms}, \delta p_\mathrm{rms}, \delta \theta_\mathrm{rms}) =(\SI{0}{\permil}, \SI{0}{nm}, \SI{0}{mrad})$ to $(\SI{10}{\permil}, \SI{10}{nm}, \SI{10}{mrad})$, i.e. increasing the perturbation scale factor from $P=0$ to $P=10$. Figure \ref{fig:yield_overview} shows the results of this analysis.
While all architectures are able to reach the required 30--50 planets within the investigated time frames and perturbation levels, we do see significant differences in their performances. For instance, within the typical detection campaign duration of two years \citep[e.g.][]{Quanz2022}, the DBW-X detects $\approx 66$ ($50$), the K4-Kite $\approx 73$ ($54$), and the K5-Pentagon $\approx 57$ ($37$) planets under the lowest (highest) perturbation levels.
These numbers are higher than in previous studies \citep[e.g.][]{Kammerer2022, https://doi.org/10.3929/ethz-c-000788668}, but are expected due to significant differences in the underlying stellar sample, instrument parameters such as throughput, instrumental noise-related considerations, and different detection thresholds.\par

In addition to making fewer detections in the same time, the K5-Pentagon appears to be most strongly impacted by increasing perturbation levels. We examine this further by fitting a second-order polynomial in the mission time, $t_\text{m}$, and perturbation level, $P$, (light red dashed lines in Figure \ref{fig:yield_overview}) to the number of detections,
\begin{equation}\label{eq:poly_fit}
    N_\text{det}(t_\text{m}, P)\approx a_0 + a_1 t_\text{m} + a_2 P + a_3 t_\text{m}^2 + a_4 P^2 + a_5 t_\text{m}P.
\end{equation}
The numerically fitted coefficients are listed in Table \ref{tab:coefficients}.
\begin{table}
\centering
    \begin{threeparttable}[b]
    \caption{Coefficients of the second-order polynomial fits in the mission time and perturbation level as given in Equation (\ref{eq:poly_fit}).}
    \label{tab:coefficients}
    \begin{tabular*}{\columnwidth}{@{\extracolsep{\fill}} l c c c c c c @{}}
    \toprule
         & $a_0$ & $a_1$\tnote{a} & $a_2$ & $a_3$\tnote{b} & $a_4$ & $a_5$\tnote{a}\\\midrule
        DBW-X &10.10 & 36.51 & 0.03 & -4.11 & -0.05 & -0.61\\
        K4-Kite & 11.00 & 40.08 & -0.11 & -4.52 & -0.03 & -0.70\\
        K5-Pentagon & 10.27 & 30.14 & -0.64 & -3.34 & 0.01 & -0.71\\
        \bottomrule
    \end{tabular*}
    \begin{tablenotes}
        \item [a] In units of $\SI{}{yr^{-1}}$.
        \item [b] In units of $\SI{}{yr^{-2}}$.
    \end{tablenotes}
    \end{threeparttable}
\end{table}
The relatively high values for $a_1$ confirm a strong mission time dependence for all three architectures, as expected. The negative values for $a_3$ suggest a decreasing rate of new detections as mission time increases, as the scheduler prioritizes easily detectable targets, leaving the remaining ones progressively harder to detect. As for the dependence on the perturbation level, all three show similar values for $a_5$, corresponding to the mission time-perturbation level cross term. The K5-Pentagon, however, additionally shows a significant linear dependence on the perturbation level.\par

We can condense these findings into two key results, namely that 1) for the same mission time and perturbation level, the K4-Kite performs best, closely followed by the DBW-X, followed with some margin by the K5-Pentagon, and 2) for a constant mission time, the performance of the K5-Pentagon deteriorates faster upon increased perturbation levels than the DBW-X and the K4-Kite. We further discuss these two findings in Section \ref{subsec:dis:k5}.

\subsection{Properties of Detected Planets}\label{subsec:properties_of_detections}
    
\begin{figure*}
    \centering
    \includegraphics[width=\linewidth]{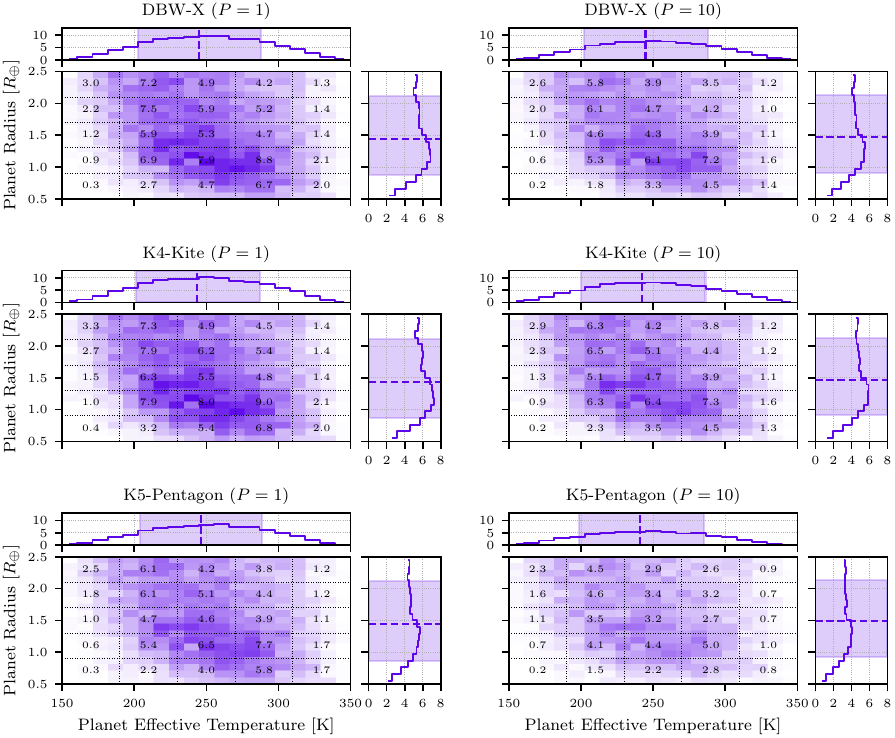}
    \caption{The demographics of all detected planets for a mission time of $\SI{1}{yr}$. Perturbation levels are $(\delta A_\mathrm{rms}, \delta p_\mathrm{rms}, \delta \theta_\mathrm{rms}) =(\SI{1}{\permil}, \SI{1}{nm}, \SI{1}{mrad})$, i.e. $P=1$ (left column), and $(\delta A_\mathrm{rms}, \delta p_\mathrm{rms}, \delta \theta_\mathrm{rms}) =(\SI{10}{\permil}, \SI{10}{nm}, \SI{10}{mrad})$, i.e., $P=10$ (right column). The dashed lines in the one-dimensional histograms show the median and the shaded areas the 16th-84th percentile range.}
    \label{fig:2d_detection_space}
\end{figure*}

In a second analysis, we investigate the properties of the detected planets. Figure \ref{fig:2d_detection_space} shows the radius and effective temperature distributions of all detected planets per architecture for low instrument perturbation levels ($P=1$, left) and high levels ($P=10$, right). 
We can indeed confirm the two key results from Section \ref{subsec:yields_sensitivity} across essentially the entire parameter space, as there seem to be no preferred regions where either of the architectures performs especially well or poorly. However, we do find the largest shift towards cooler  median effective temperature for the K5-Pentagon upon increased perturbation levels, $\Delta T_{\text{p}, \text{eff}}=\SI{-5.2}{K}$. For the DBW-X and K4-Kite we find $\Delta T_{\text{p}, \text{eff}}=\SI{-0.4}{K}$ and $\Delta T_{\text{p}, \text{eff}}=\SI{-1.3}{K}$, respectively. This shift is generally expected, as increased instrumental perturbations will favor farther out planets over close-in ones, the latter of which typically have higher effective temperatures.

%
%

\section{Discussion}\label{sec:discussion}

\subsection{Performance of the K5-Pentagon}\label{subsec:dis:k5}
In Section \ref{sec:results} we have found the worst performance and strongest sensitivity to instrument perturbations for the K5-Pentagon architecture. As mentioned in Section \ref{sec:intro}, \cite{Hansen2022} have also compared the performance of the three architectures considered here, albeit without explicit modeling of instrumental perturbations. Interestingly, they find the best performance for the K5-Pentagon and a worse, but similar, performance for the DBW-X and K4-Kite. Going forward with the architecture trades, understanding where these differences originate from is crucial and, indeed, the analysis by \cite{Hansen2022} differs significantly from ours in several aspects. First, their underlying stellar catalog is based on the LIFE-StarCat 3 database and includes not only FGK, but also M-type stars, while the targets are restricted to distances within $\SI{20}{pc}$. Second, their planet population for FGK stars is based on NASA's ExoPAG SAG13 \citep[][]{Kopparapu2018} and covers a much wider radius and effective temperature range than the one used in this work. Third, as anticipated in Section \ref{sec:intro}, their yield estimates are based on the assumption of constant integration times per target rather than scheduler-distributed observing times. Additionally, in this work we use a Gaussian FOV taper function \citep[][]{https://doi.org/10.48550/arxiv.2602.02279} whereas \cite{Hansen2022} assume a flat FOV. Considering the shape and position of the maximum of the effective response in Figure \ref{fig:architecture_overview} (bottom) it is apparent that a Gaussian taper function may affect both the shape and position of the maximum, predominantly for architectures with maxima at larger separations. Additionally, since the FOV is a function of the aperture diameter, the use of different aperture sizes will cause different architectures to be differently affected by the taper. However, the smaller aperture diameters assumed for the case of the K5-Pentagon would actually result in a performance increase relative to the other two architectures considered here.\par

\begin{figure}
    \centering
    \includegraphics[width=\linewidth]{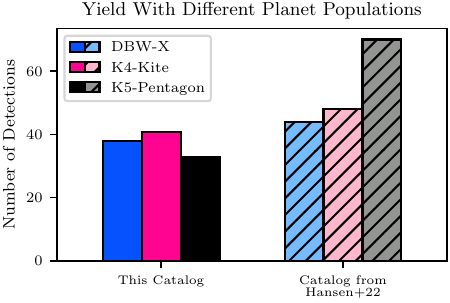}
    \caption{Comparison of the number of detected temperate terrestrial planets in the HZ within $\SI{20}{pc}$ around FGK stars only. All numbers have been calculated with the framework presented in this work and assumed a mission time of $\SI{1}{yr}$ and no instrument perturbations. The left three bars are based on the catalog used in this work, while the right bars are based on the catalog used by \cite{Hansen2022}.}
    \label{fig:catalog_comparison}
\end{figure}

Considering all these methodological differences, we have identified the different underlying target catalog as the main reason to explain the discrepancy in the results. In fact, if we apply our framework to the catalog used by \cite{Hansen2022}, we also find the best performance for the K5-Pentagon, as illustrated in Figure \ref{fig:catalog_comparison}.
Given that assumptions on the stellar sample and the planetary populations used within the LIFE collaboration have changed significantly since the publication by \cite{Hansen2022} and the catalog used in this work is based on the most recent assumptions, we expect the results presented here to be in line with the current mission concept of LIFE. Yet, this comparison highlights an important issue: While the yield estimates generally depend on the assumptions in the underlying catalogs, this dependence varies for different architectures. This must be taken into account in the context of architecture trades for LIFE.
\par

\begin{figure}
    \centering
    \includegraphics[width=1\linewidth]{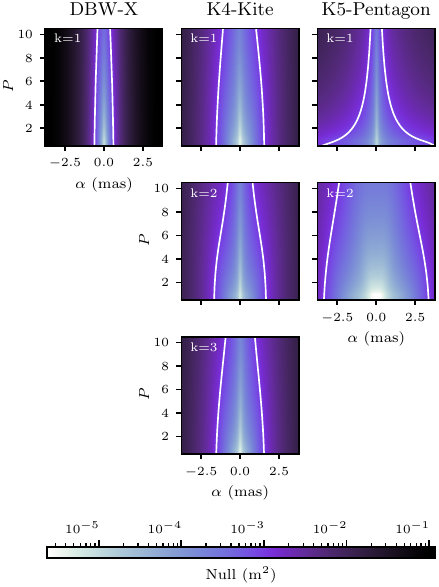}
    \caption{The null as a function of perturbation levels for all architectures and kernels, increasing from $(\delta A_\mathrm{rms}, \delta p_\mathrm{rms}, \delta \theta_\mathrm{rms}) =(\SI{1}{\permil}, \SI{1}{nm}, \SI{1}{mrad})$, i.e., $P=1$, to $(\SI{10}{\permil}, \SI{10}{nm}, \SI{10}{mrad})$, i.e., $P=10$. Shown along the $x$-axis is the cross section of the modulation efficiency at $\SI{4.1}{\mu m}$ as defined in Equation (\ref{eq:mod_eff}), illustrating the central region of the instrument response with high star suppression. The white line corresponds to the $10^{-3}$ contour. The values have been interpolated for this illustration.}
    \label{fig:null}
\end{figure}

We now turn to the second key result from Section \ref{sec:results}, i.e. the stronger sensitivity to perturbations of the K5-Pentagon. To further clarify this finding, we investigate the shape and depth of the nulls of all architectures and trace how they change upon increasing perturbation levels. Here, we use the modulation efficiency given by Equation (\ref{eq:mod_eff}) as a representation of the null and calculate it at $\lambda \approx \SI{4.1}{\mu m}$. This is illustrated in Figure \ref{fig:null}.
Note that the nulling baselines of the respective architectures are optimized for the HZ of a solar analog at $\SI{10}{pc}$. Apparently, at zero perturbations, the K5-Pentagon has the widest nulls, followed by the K4-Kite and then the DBW-X, as indicated by the $10^{-3}$-contours. Since a wider null generally translates to better stellar suppression, this helps explain why both kernel nullers can achieve better radius limits in Figure \ref{fig:sensitivity_limits_comparison} (bottom panel), despite having a smaller effective response amplitude (top panel) than the DBW-X. Upon increasing perturbation levels, all kernels show an increase of the null floor. This is most clear for the first kernel of the K5-Pentagon showing the steepest decline in the width of the null for higher perturbation levels. A similar effect has already been seen in Figure 4 from \cite{Hansen2023}, which shows a comparison of the modulation efficiency of the two K5-Pentagon kernels under several realizations of random reflectance errors in the beam splitters. Indeed, the first kernel appears to be much more sensitive to these errors, in line with our findings in Figure \ref{fig:null}.\par

Finally, we note that the introduction of stricter lower nulling baseline limits as discussed in \cite{https://doi.org/10.48550/arxiv.2605.06648} may shift the results of our performance comparison in favor of the K5-Pentagon. The median nulling baselines, considering only the detected temperate terrestrial HZ planets, are $\SI{16.6}{m}$ for the DBW-X, $\SI{11.8}{m}$ for the K4-Kite, and $\SI{20.0}{m}$ for the K5-Pentagon. Forcing the DBW-X and K4-Kite to longer minimum nulling baselines of e.g. $\SI{20}{m}$ would result in a reduction in their obtainable planet signal, yet impact the K5-Pentagon less significantly with its preference for longer nulling baselines.

\subsection{Limitations of the Instrument Performance Model}\label{subsec:dis:limitations}
As described in Section \ref{subsec:instrument_performance_model}, the calculation of the radius limits with Equation (\ref{eq:sensitivity_limit_radius}) is based on the Neyman-Pearson test. An underlying assumption of that test is the whiteness of the data. In the current state of the framework, we assume the noise covariance estimate required for the whitening to match the true noise covariance, $\bvec{\Sigma}$, up to stochastic variations arising from independent draws of shot noise and instrument perturbations. This leads to efficient whitening and also enables the use of Equation (\ref{eq:radius_limit_scaling}) to scale the radius limits obtained at a reference time, $t_0$, to another time, $t$.\par

In the future, however, more sophisticated methods may be used to obtain more realistic, but likely less precise, estimates of $\bvec{\Sigma}$. This may result in more residual correlations in the data after whitening, resulting in an empirical distribution of the Neyman-Pearson test that is different from the theoretical one. Similarly, the use of an actual estimate of the planet model, $\hat{\bvec{x}}$, rather than the true model, $\bvec{x}$, in Equation (\ref{eq:whitening}), may lead to a different distribution of the test statistic (this test statistic is referred to as $T_B$ in \cite{Ceau2019}). Recalling that the Neyman-Pearson test represents the optimal test for our detection problem, these changes will result in a generally less powerful test statistic. These considerations are particularly relevant in two respects. First, the validity of Equations (\ref{eq:sensitivity_limit_radius}) and (\ref{eq:radius_limit_scaling}) depends on the assumptions underlying the covariance estimation and hypothesis tests. Advances in calibration or post-processing methods may therefore require these relations to be revised accordingly. Second, because the three architectures differ in both the number of kernels and the structure of their noise covariances, departures from the assumptions considered here may not affect their performance equally. Quantifying such architecture-dependent losses will therefore be an important aspect of future work.

\subsection{Prospects of The Framework}
Our framework is built in a modular fashion and essentially splits into four parts: one of synthetic data generation, one of data post-processing or calibration, one of performance estimation, and, finally, one of mission scheduling. The models we currently use in each of these parts could be exchanged by others in the future. Changes to one of the parts may also require changes in others, as discussed in Section \ref{subsec:dis:limitations} in the context of the data post-processing and performance estimation.\par
A major benefit of the framework is the usage of \textsc{PHRINGE} for the data generation part. Not only is it able to simulate arbitrary architectures, it also does so in the time-domain, explicitly tracking the state of the instrument at each point in time. This allows for a straightforward extension of the instrument model to arbitrary details or complexity, enabling us to investigate specific instrumental implementation details in the context of detection yields. As such, the framework provides a robust foundation upon which future developments in any of those four parts can build.

%
%

\section{Summary \& Conclusion}\label{sec:conclusion}
We have presented a framework to validate the performance of an arbitrary instrument architecture against the science requirements of the LIFE space mission. An integral part of that framework is the modeling of instrument perturbations and the post-processing of the resulting correlated errors. Even though this currently comes with some limiting assumptions, the versatile nature of the included instrument model will facilitate a continuous improvement of the framework alongside future developments in calibration and post-processing.\par

We have applied the framework to three different architectures, 1) the DBW-X, the current reference design for LIFE, 2) the K4-Kite, a four-kernel nuller in a kite configuration, and 3) the K5-Pentagon, a five-kernel nuller in a regular pentagon configuration. We condense our analysis into two main findings: 1) The K4-Kite yields the largest number of detected temperate terrestrial planets in the HZ across the range of planet radii and effective temperatures considered here. 2) The DBW-X and the K4-Kite show a similar robustness to instrument perturbations, whereas the K5-Pentagon loses more planets upon increasing perturbation levels. These findings, however, depend on a number of factors that are specific to this study, such as the adopted stellar sample and planet population, the baseline optimization procedure, and the adopted relative scaling of the amplitude, phase, and polarization perturbations. In particular, a comparison with the results of \cite{Hansen2022} demonstrates that the stellar and planet population can have a significant impact on the relative performance of these architectures. Our results therefore identify the K4-Kite as the best-performing architecture within the assumptions explored here, rather than establishing it as the generally preferred architecture for LIFE, and highlight the  intrinsic complexity of such architecture comparisons. Further, our analysis does not include a consideration of the technical implementation of these three architectures. The kernel nullers considered here are likely more complex to implement due to, e.g., the larger number of inputs and/or outputs or the need for more complex phase shifts \citep[][]{Hansen2023}. This must be taken into account when trading different architectures.\par

Our work shows the capability of such a framework to expose the preferred detection space of planet parameters of a given architecture as a function of instrument perturbations. It thus not only allows for a re-evaluation of known architectures; the notion of the effective response introduced in this work can also aid the exploration of new architectures. Finally, the framework presented here lays the foundation for enabling large-scale systematic architecture trades in the context of the ongoing definition of the final design of LIFE.

%
%


\begin{acknowledgments}
    We thank the anonymous referee for their valuable and constructive feedback, which helped improve the clarity and quality of this manuscript.
    This work has been carried out within the framework of the NCCR PlanetS supported by the Swiss National Science Foundation under grants 51NF40\_182901 and 51NF40\_205606. It has further received funding from the Research Foundation - Flanders (FWO) under the grant number 1234224N.
\end{acknowledgments}

\begin{contribution}
    P.A.H performed the analyses presented here and wrote the manuscript. F.A.D., R.L., and J.T.H. significantly contributed to the outcome of this study through many invaluable discussions. A.M.G. and S.P.Q. supported this work by providing access to the necessary resources. All co-authors commented on the manuscript.
\end{contribution}

\software{Within the framework presented here we have used \textsc{PHRINGE} \citep[][]{https://doi.org/10.5281/zenodo.16615127} and \textsc{LIFEsim} \citep[][]{Dannert2022}. ChatGPT was used to assist with code development and to improve the grammar and style of selected sentences in this work.}

%
%


\appendix

\section{Mathematical Representation of Architectures}\label{sec:app_math_rep_arch}
In this work, an instrument architecture is specified through two aspects, namely the array configuration and the beam combiner scheme. Mathematically, these can both be described through matrices that we will call the "array configuration matrix" and the "complex amplitude transfer matrix", respectively, in the following. Generally, the array configuration matrix, $\bvec{A}$, is a real matrix of shape ${2\times n_\text{in}}$ and contains the $x$- and $y$-positions of the $n_\text{in}$ collectors, and the complex amplitude transfer matrix, $\bvec{M}$, is a complex matrix of shape ${n_\text{out}\times n_\text{in}}$ that describes which input beams are combined into which output beams. The kernels, i.e. differential outputs, are obtained upon multiplication of a kernel matrix, $\bvec{K}$, of shape $n_k\times n_\text{out}$ and $\bvec{M}$.\par
For the DBW-X, the array configuration is given by
\begin{equation}
    \bvec{A}_\text{X}(t)=
\frac{b_\text{n}}{2}\cdot\bvec{Q}(t)\cdot\begin{bmatrix}
    q & q & -q & -q\\
    1 & -1 & -1 & 1
\end{bmatrix},
\end{equation}
where $q=6$ is the baseline ratio and $\bvec{Q}$ is a rotation matrix defined as
\begin{equation}
\bvec{Q}(t)=
\begin{bmatrix}
\cos\left(\frac{2\pi t}{t_\text{mod}}\right) & -\sin\left(\frac{2\pi t}{t_\text{mod}}\right)\\
\sin\left(\frac{2\pi t}{t_\text{mod}}\right) & \cos\left(\frac{2\pi t}{t_\text{mod}}\right)
\end{bmatrix},
\end{equation}
and $t_\text{mod}$ is the modulation period of the observation; i.e. here the time needed to complete a full array rotation. The DBW beam combiner can be described as \citep[][]{Dannert2022}
\begin{equation}
\bvec{M}_\text{DBW}=
    \frac{1}{2}\begin{bmatrix}
        0 & 0 & \sqrt{2} & \sqrt{2}\\
        \sqrt{2} & \sqrt{2} & 0 & 0\\
        1 & -1 & - \mathrm{e}^{i\pi /2} & \mathrm{e}^{i\pi /2}\\
        1 & -1 & \mathrm{e}^{i\pi /2} & -\mathrm{e}^{i\pi /2}
    \end{bmatrix}.
\end{equation}
The kernel is given by
\begin{equation}
    \bvec{K}_\text{DBW}=\begin{bmatrix}
        0 & 0 & 1 & -1
    \end{bmatrix}.
\end{equation}\par
The array configuration matrix for the K4-Kite architecture is given by
\begin{equation}
    \begin{aligned}
        \bvec{A}_\text{Kite}=&\frac{b_\text{n}}{2\sqrt{1+c^2}}\cdot\bvec{Q}(t)\\
        &\cdot \begin{bmatrix}
            \cos\left(\frac{\pi}{2-\beta}\right) & \cos\left(\frac{\pi}{2}\right) & \cos\left(\frac{\pi}{2+\beta}\right) & \cos\left(\frac{3\pi}{2}\right)\\
            \sin\left(\frac{\pi}{2-\beta}\right) & \sin\left(\frac{\pi}{2}\right) & \sin\left(\frac{\pi}{2+\beta}\right) & \sin\left(\frac{3\pi}{2}\right)
        \end{bmatrix},
    \end{aligned}
\end{equation}
where $c=1.69$ and $\beta=2\arctan(1/c)$ \citep[][]{Hansen2022}. The beam combiner can be described by
\begin{gather}
    \begin{aligned}
        &\bvec{M}_\text{K4}=\frac{1}{4}\\
        &\cdot\begin{bmatrix}
            2 & 2 & 2 & 2\\
            1+\mathrm{e}^{i\pi/2}& 1-\mathrm{e}^{i\pi/2}& -1+\mathrm{e}^{i\pi/2}& -1-\mathrm{e}^{i\pi/2}\\
            1-\mathrm{e}^{-i\pi/2} & -1-\mathrm{e}^{-i\pi/2} & 1+\mathrm{e}^{-i\pi/2} & -1+\mathrm{e}^{-i\pi/2}\\
            1+\mathrm{e}^{i\pi/2} & 1- \mathrm{e}^{i\pi/2} & -1-\mathrm{e}^{i\pi/2} & -1+\mathrm{e}^{i\pi/2}\\
            1-\mathrm{e}^{-i\pi/2} & -1-\mathrm{e}^{-i\pi/2} & -1+\mathrm{e}^{-i\pi/2} & 1+\mathrm{e}^{-i\pi/2}\\
            1+\mathrm{e}^{i\pi/2} & -1-\mathrm{e}^{i\pi/2} & 1-\mathrm{e}^{i\pi/2} & -1+\mathrm{e}^{i\pi/2}\\
            1-\mathrm{e}^{-i\pi/2} & -1+\mathrm{e}^{-i\pi/2} & -1-\mathrm{e}^{-i\pi/2} & 1+\mathrm{e}^{-i\pi/2}
    \end{bmatrix}
    \end{aligned}
\end{gather}
with kernels
\begin{equation}
    \bvec{K}_\text{K4}= \begin{bmatrix}
        0 & 1 & -1 & 0 & 0 & 0 & 0\\
        0 & 0 & 0 & 1 & -1 & 0 & 0\\
        0 & 0 & 0 & 0 & 0 & 1 & -1
    \end{bmatrix}.
\end{equation}\par
Finally, the K5-Pentagon configuration is described by
\begin{equation}
    \begin{aligned}
        \bvec{A}_\text{Pentagon}=& \;0.851 \cdot b_\text{n}\cdot \bvec{Q}(t)\\
        &\cdot \begin{bmatrix}
            1 & \cos\left(\frac{2\pi}{5}\right) & \cos\left(\frac{4\pi}{5}\right) & \cos\left(\frac{6\pi}{5}\right) & \cos\left(\frac{8\pi}{5}\right)\\
            0 & \sin\left(\frac{2\pi}{5}\right) & \sin\left(\frac{4\pi}{5}\right) & \sin\left(\frac{6\pi}{5}\right) & \sin\left(\frac{8\pi}{5}\right)
        \end{bmatrix}
    \end{aligned}.
\end{equation}
The complex amplitude transfer matrix is given by
\begin{equation}
    \bvec{M}_\text{K5}=\frac{1}{\sqrt{5}}\begin{bmatrix}
        1&1&1&1&1\\
        1 & \mathrm{e}^{i2\pi /5} & \mathrm{e}^{i2\pi /5} & \mathrm{e}^{i2\pi /5} & \mathrm{e}^{i2\pi/5}\\
        1 & \mathrm{e}^{i4\pi /5} & \mathrm{e}^{i8\pi /5} & \mathrm{e}^{i2\pi /5} & \mathrm{e}^{i6\pi/5}\\
        1 & \mathrm{e}^{i6\pi /5} & \mathrm{e}^{i2\pi /5} & \mathrm{e}^{i8\pi /5} & \mathrm{e}^{i4\pi/5}\\
        1 & \mathrm{e}^{i8\pi /5} & \mathrm{e}^{i6\pi /5} & \mathrm{e}^{i4\pi /5} & \mathrm{e}^{i2\pi/5}
    \end{bmatrix}
\end{equation}
with kernels
\begin{equation}
    \bvec{K}_\text{K5}=\begin{bmatrix}
        0 & 1 & 0 & 0 &-1\\
        0 & 0 & 1 & -1 & 0
    \end{bmatrix}.
\end{equation}

\section{Neyman-Pearson Test}\label{sec:app_hypothesis_testing}
As mentioned in Section \ref{subsec:instrument_performance_model}, we assume the (whitened) data is described by either noise only or noise plus signal,
\begin{equation}
    \begin{cases}
        \mathcal{H}_0: & \bvec{y}=\bvec{n},\\
        \mathcal{H}_1 : & \bvec{y}=\bvec{x}+\bvec{n},
    \end{cases}
\end{equation}
under the null hypothesis, $\mathcal{H}_0$, and the alternative hypothesis, $\mathcal{H}_1$, respectively. Using the definition of the Neyman-Pearson test \citep[][]{Neyman1933, Ceau2019},
\begin{equation}
    T(\bvec{y}, \bvec{x})=\bvec{y}^T\bvec{x},
\end{equation}
and recalling that $\bvec{n}\sim \mathcal{N}(\mu=0, \sigma^2=\mathbf{I})$, we find that the test statistic is distributed as
\begin{equation}\label{eq:np_distribution}
    \begin{cases}
        \mathcal{H}_0: & T(\bvec{y},\bvec{x})\sim\mathcal{N}(\mu=0, \sigma^2=||\bvec{x}||^2),\\
        \mathcal{H}_1: & T(\bvec{y}, \bvec{x})\sim\mathcal{N}(\mu=||\bvec{x}||^2, \sigma^2=||\bvec{x}||^2).
    \end{cases}
\end{equation}
To claim a detection or non-detection, $T$ is compared to a detection threshold,
\begin{equation}
    \gamma=||\bvec{x}||\cdot \Phi^{-1}(1-P_\text{fa}) \underset{\mathcal{H}_1}{\overset{\mathcal{H}_0}{\gtrless}} T(\bvec{y}, \bvec{x}),
\end{equation}
upon which either the alternative or null hypothesis is accepted. Using the definition of the probability of false alarm and the probability of detection,
\begin{equation}
    \begin{aligned}
        P_\text{fa} \coloneqq \mathrm{Pr}\left(T(\bvec{y}, \bvec{x}) > \gamma \;|\; \mathcal{H}_0\right),\\
        P_\text{det} \coloneqq \mathrm{Pr}\left(T(\bvec{y}, \bvec{x}) > \gamma \;|\; \mathcal{H}_1\right),
    \end{aligned}
\end{equation}
we can write the relation between the two probabilities that we have specified in Equation (\ref{eq:roc}), which serves as the basis for the sensitivity calculations in this work.

\section{Statistical Rationale for the Effective Response}\label{sec:app_eff_response}
As motivated in Section \ref{subsec:comparing_architectures}, the effective response serves as a proxy to determine the position of maximum sensitivity in the FOV based on the geometry of a given instrument architecture. We thus want to define the effective response such that it is proportional to the magnitude of the raw, i.e. unwhitened, signal as expressed earlier in Equation (\ref{eq:data_model}),
\begin{equation}\label{eq:signal_magnitude}
    \Xi\propto ||\bvec{x'}||=\sqrt{\sum_ix_i'^2}.
\end{equation}
Inserting the definition of the planet model $x_i'$ in terms of the detector counts in the original kernel, wavelength, and time dimensions,
\begin{equation}\label{eq:planet_counts}
    N_{\text{p}, k, \ell, t} \propto \Delta \tau_t \Delta\lambda_\ell F_{\text{p}, \ell}  R_{k \ell, t},
\end{equation}
where $F_{\text{p}, \ell}$ is the flux of the planet \citep[][]{Huber2025}. Inserting Equation (\ref{eq:planet_counts}) into Equation (\ref{eq:signal_magnitude}) yields the expression for the effective response given in Equation (\ref{eq:effective_response}).

\section{Sensitivity to Individual Perturbation Levels}\label{sec:app_sensitivity_perturbation_ratio}

\begin{figure*}
    \centering
    \includegraphics[width=\linewidth]{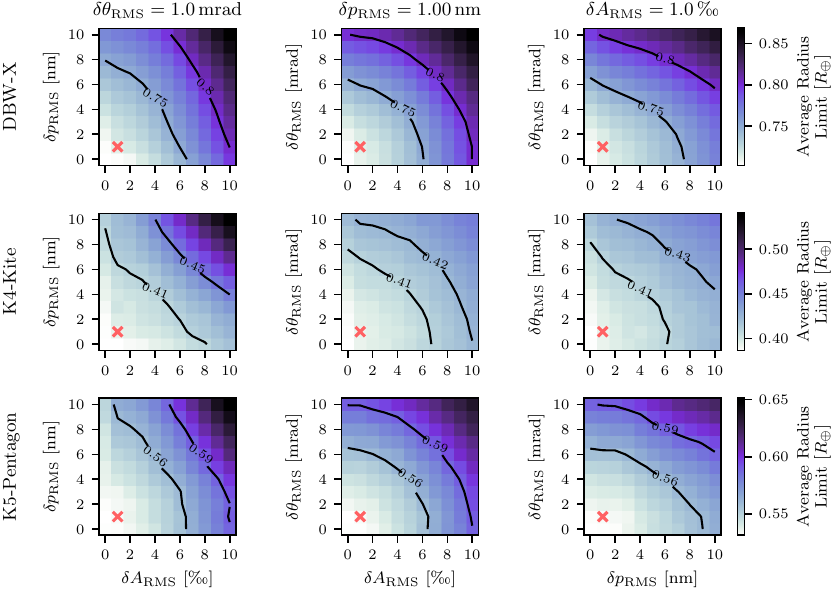}
    \caption{Radius limits for the DBW-X (top), K4-Kite (middle), and K5-Pentagon (bottom) across different combinations of perturbation levels within the ranges $\delta A_\text{rms}\in [0, 10] \permil$, $\delta p_\text{rms}\in [0, 10] \SI{}{nm}$, $\delta \theta_\text{rms}\in [0, 10] \SI{}{mrad}$. The first column keeps the polarization perturbation constant, the second the piston perturbation and the third the amplitude perturbation, respectively. The radius limits are calculated for an Earth twin around a Sun twin at \SI{10}{pc} for a separation of $\SI{100}{mas}$. Black lines indicate contours of constant radius limit levels, while the orange cross marks the reference perturbation combination adopted for the yield estimates, corresponding to $P=1$.}
    \label{fig:app_sensitivity_perturbation_scaling}
\end{figure*}

In this study, we have used a fixed relative scaling of the amplitude, piston, and polarization perturbations, which corresponds to a one-dimensional line in a three-dimensional space of possible combinations. Because the architectures may exhibit different relative sensitivities to the individual perturbation terms, their comparative performance could in principle depend on the particular scaling between these terms. This raises the question whether a fixed relative scaling provides a suitable basis for comparing different architectures. To address this, we have calculated radius limits at \SI{100}{mas} on a three-dimensional grid of amplitude, piston, and polarization perturbation levels for an example case of an Earth twin around a Sun twin at \SI{10}{pc}. Representative two-dimensional slices through this grid are shown in Figure \ref{fig:app_sensitivity_perturbation_scaling}.
While the absolute values of the radius limits per architecture vary significantly, their overall dependence on the individual perturbation terms is qualitatively similar, as indicated by the broadly comparable contour lines in the panels. This suggests that none of the architectures exhibits a fundamentally different relative sensitivity to amplitude, piston, or polarization perturbations within the considered parameter range, and that the comparative performance is therefore unlikely to be primarily driven by the specific relative perturbation scaling adopted here.

\bibliography{bib}{}
\bibliographystyle{aasjournalv7}



\end{document}